# Tandem Neural Network Enhanced Frequency-Domain Thermoreflectance for Depth-Resolved Thermal Characterization

Haobo Yang[1], Yuhan Yao[1,2], Jianfeng Zhang[3], Jinlei Yang[3], Jianjian Li[3], Ronggui Yang[1,4], Xin Qian[1*]

[1] School of Energy and Power Engineering, Huazhong University of Science and Technology, Wuhan, Hubei 430074, China

[2] State Key Laboratory of Coal Combustion, Huazhong University of Science and Technology, Wuhan, Hubei 430074, China

[3] Key Laboratory of Thorium Energy, Shanghai Institute of Applied Physics, Chinese Academy of Sciences, Shanghai 201800, China

[4] College of Mechanics and Engineering Science, Peking University, Beijing 100871, China

*Corresponding email: xinqian21@hust.edu.cn

## ABSTRACT

Spatial mapping of thermal properties is critical for unveiling structure-property relations in energy and functional materials. While in-plane mapping can be performed through scanned or wide-field surface imaging, nonintrusive depth profiling is difficult because the inversion problem is ill-posed: different thermal conductivity distributions can correspond to the same surface-detected signal. Here, we developed an AI-enabled pump-probe method for depth-profiling thermal conductivity by combining the tandem neural network (TNN) with frequency-domain thermoreflectance (FDTR). TNN-FDTR couples the property-reconstruction network with a forward network that calculates thermal phases from the property profile and compares them with experimental data to ensure consistency. This structure rules out unphysical fluctuations and signal-inconsistent predictions, improving reconstruction robustness. We applied this method to reconstruct the depth-dependent thermal conductivity of $He^{2+}$-irradiated SiC. The reconstructed low-conductivity region spatially coincides with the experimentally observed damage band. The profiles further resolve depth-dependent thermal recovery after annealing. The conductivity increase outside the buried damage band corresponds to defect recovery, whereas persistent suppression within the band is consistent with incomplete recrystallization and residual structural disorder. Our approach transforms FDTR into a nondestructive depth-resolved thermal characterization tool for identifying buried property variations and damage evolution in inhomogeneous materials.

# Introduction

Spatially resolved thermal characterization is pivotal for unveiling the correspondence between material structure and performance, essential for the development of advanced thermal functional materials, interfaces, and devices[1–4]. Both scanning-based and wide-field thermal imaging techniques have been well-developed to probe in-plane thermal property variation across the sample surface. Scanning methods build high-fidelity property images pixel-by-pixel through repetitive local measurements, such as the pump–probe thermal property microscopy[5–7] and scanning thermal microscopy (SThM)[8,9]. In contrast, wide-field methods, such as CCD/CMOS-based transient thermoreflectance imaging[10], enable high-throughput parallel mapping over larger surface areas[11]. These techniques of thermal property imaging have been applied to visualize thermal properties in a wide range of nano/micro-architecture materials, including thermal barrier coatings[12,13], thermal interface materials (TIMs)[14], nano/micro-composites[15,16], and compositionally graded alloys[17–19], providing unprecedented insights into how structural textures affect thermal transport properties, including grain boundaries[20–22], defects[23,24], ion intercalation[25], ferroelectric domains[26], and interfacial structures[27,28].

Despite these advances in in-plane thermal mapping, cross-plane thermal property reconstruction remains challenging. Depth-dependent thermal transport can arise when the material structure is textured at different depths during growth, processing, or damage accumulation, including chemical-vapor-deposited polycrystalline diamond[29,30], ion-implanted semiconductors[31], and radiation-damaged nuclear or aerospace materials[32,33]. While lateral imaging can still be performed if the sample cross-section can be exposed, such destructive sample preparation can be challenging for fragile and very thin materials. Non-intrusive depth profiling can be achieved using pump–probe thermoreflectance[5], where the surface thermal response is an integrated result of heat dissipation inside the sample at all depths[34]. Several studies [30,35] have demonstrated that the depth-dependent thermal property can be reconstructed by fitting the experimental thermoreflectance signal assuming a special function $\kappa(z)$ with fitting parameters. However, such functional fitting approach require prior knowledge about the shape of property distribution, which might be unknown before measurements. This limitation has recently been alleviated by supervised machine-learning approaches, such as kernel ridge regression (KRR)[36] and deep neural networks (DNN)[37], which enable direct reconstruction of depth-dependent thermal properties from surface-detected thermoreflectance signals. However, in pump–probe thermoreflectance measurements, the measured signal represents an integral response of subsurface thermal properties governed by diffusive heat transport[38]. Consequently, unphysical profiles with artificial oscillations can generate phase responses nearly identical to those from realistic profiles, reflecting the ill-posed nature of the inversion problem. This ill-posedness introduces instability in network training and yields inaccurate reconstructions[39]. Moreover, the phase sensitivity to $\kappa(z)$ is nonuniform[40–42]. Supervised losses that solely penalize differences between reconstructed and ground-truth thermal conductivity may therefore underemphasize errors in highly phase-sensitive regions while being dominated by larger errors in weakly sensitive regions. This imbalance can reduce reconstruction accuracy and yield thermal-conductivity estimates that are inconsistent with the measured phase response.

To overcome these limitations in depth-dependent profile inversion, we develop a framework of tandem neural-network enhanced frequency-domain thermoreflectance (TNN-FDTR) for robustly reconstructing depth-dependent thermal-conductivity profiles from surface-detected thermal phase signals. The key innovation of TNN-FDTR is that it couples inverse prediction with forward-model consistency, requiring the reconstructed profile not only to match the ground truth profile during supervised training but also to regenerate the input FDTR signal. By embedding experimental-data consistency into the training process, TNN-FDTR can rule out unphysical and signal-inconsistent profiles, thereby stabilizing convergence during the training process and improving the robustness of the reconstructed depth-dependent thermal-conductivity profiles relative to an inverse-only model[43,44]. We validate TNN-FDTR by reconstructing a wide range of depth-dependent thermal-conductivity profiles without imposing prior assumptions on their functional forms. We further apply TNN-FDTR to $He^{2+}$-irradiated SiC before and after annealing, demonstrating its ability to locate buried irradiation damage and track the depth-resolved recovery of thermal conductivity after thermal treatment. Together, these results demonstrate that TNN-FDTR provides a practical route toward nondestructive, depth-resolved thermal characterization of inhomogeneous materials and buried damage structures.

# Results

## Challenges in depth-profile reconstruction

Reconstructing depth-dependent thermal properties from surface-detected FDTR signals is challenging, because this inversion problem is ill-posed. A representative example is shown in Fig. 1. In Fig. 1(a), we show two profiles of depth-dependent thermal conductivity $\kappa(z)$: a physically plausible profile with a smooth decrease in a certain depth region, and an unphysical one with large-amplitude fluctuations. Interestingly, these two profiles can generate nearly identical thermal phase responses $\phi(\omega)$ detected at the sample surface; see Fig. 1(b). Such nonunique correspondence between the thermal phase signal and $\kappa(z)$ can be understood in a path-integral manner, where the property fluctuations are smoothed away by the path integral when computing thermal phase signals. See details as follows:

Thermal transport in a homogeneous material layer can be well described through a thermal transfer matrix[5,45]:

$$\begin{bmatrix} \theta_d \\ Q_d \end{bmatrix} = T \begin{bmatrix} \theta_0 \\ Q_0 \end{bmatrix} \tag{1}$$

where $\theta_d$ and $Q_d$ are the temperature and heat flux at the bottom surface of the layer, respectively, and $\theta_0$ and $Q_0$ are the top surface temperature and heat flux. The transfer matrix $T$ is:

$$T = \begin{bmatrix} \cosh(qd) & -\dfrac{1}{\kappa q}\sinh(qd) \\ -\kappa q \sinh(qd) & \cosh(qd) \end{bmatrix} \tag{2}$$

where $q^2 = i\omega C/\kappa + \xi^2$ is the thermal wavenumber, $\omega$ is the heating frequency, and $\xi$ denotes the in-plane Hankel variable conjugate to the radial coordinate $r$ in real space. The thermal phase can be calculated by integrating $\theta_0/Q_0$ over the laser intensity profiles.

For an inhomogeneous layer with a thermal conductivity profile of $\kappa(z)$, we can divide the material into many thin layers, and each infinite small layer can be regarded as homogeneous. Therefore, the total transfer matrix is then:

$$M[\kappa(z)] = \lim_{N \to \infty} \prod_{j=1}^{N} T_{N+1-j} \tag{3}$$

where $N$ is the total number of discretization points. $T_j = T(z_j)$ is the local transfer matrix of an infinitely thin layer:

$$T_j = \begin{bmatrix} \cosh(q_j \Delta z) & -\dfrac{1}{\kappa_j q_j} \sinh(q_j \Delta z) \\ -\kappa_j q_j \sinh(q_j \Delta z) & \cosh(q_j \Delta z) \end{bmatrix} \tag{4}$$

where $\Delta z = d/N$ and $\kappa_j = \kappa(z = j\Delta z)$ is the local thermal conductivity in the $j$-th layer. For very large $N$, each local transfer matrix is calculated as:

$$T_j \approx \mathbb{I} + \begin{bmatrix} 0 & -\dfrac{\Delta z}{\kappa_j} \\ -\left(i\omega C + \kappa_j \xi^2\right)\Delta z & 0 \end{bmatrix} \tag{5}$$

where $\mathbb{I}$ denotes the identity matrix. Substituting Eq. (5) into Eq. (3), and computing the matrix multiplication, the total transfer matrix is expressed as:

$$\begin{aligned} M[\kappa(z)] = \mathbb{I} &+ \int_0^d T_1 dz_1 + \int_{z_2}^d \int_0^{z_2} (T_2 T_1) dz_1 dz_2 \\ &+ \int_{z_3}^d \int_{z_2}^{z_3} \int_0^{z_2} (T_3 T_2 T_1) dz_1 dz_2 \, dz_3 + \cdots \end{aligned} \tag{6}$$

Eq. (6) can be denoted as:

$$M[\kappa(z)] = \hat{\mathcal{P}} \exp\left( \int_0^d T(z) dz \right) \tag{7}$$

where $\hat{\mathcal{P}}$ is the path ordering operator ensuring the local matrix at smaller depths always appears on the right-hand side when computing matrix production, analogous to the time-ordering operator $\hat{\mathcal{T}}$ in the path-integral formulation of quantum mechanics[46].

We can understand now why thermal conductivity fluctuations can be smoothed away using the leading-order term of Eq. (6) as an example. Off-diagonal terms in the matrix integration $\int_0^d T(z)dz$ will involve terms like $\int_0^d dz/\kappa(z)$ and $\int_0^d \kappa(z)\, dz$. As a result, fluctuations around a local mean will not contribute to the integral; this will lead to nonunique correspondence between the signal and $\kappa(z)$. Higher order terms of integrals can be analyzed similarly. The existence of nonunique solutions in the reconstruction can contribute to nonstable convergence during the training, limiting the robustness of depth-resolved thermal property reconstruction.

Moreover, the FDTR phase sensitivity to $\kappa(z)$ is highly nonuniform with depth and conductivity magnitude[40–42], which limits the accuracy of inverse models trained solely with $\kappa(z)$ supervision, including KRR and standard DNN models. As shown in Fig. 1(c) and (d), a 20% reduction in the low-conductivity valley represents a relatively small absolute change in $\kappa(z)$ but produces a pronounced phase variation. In contrast, a 20% increase in the high-conductivity deep region represents a much larger absolute change in $\kappa(z)$, while producing a phase response nearly indistinguishable from the reference. Thus, a small error in a phase-sensitive region may receive only a small penalty in the reconstruction loss despite its substantial experimental influence, whereas a large error in a weakly sensitive region may dominate the loss while having little effect on the measured signal. This mismatch allows KRR and DNN models to achieve a low profile-averaged error while still inaccurately reconstructing phase-sensitive subsurface features. In the following section of this article, we aim to mitigate these challenges using the TNN-FDTR framework.

## Framework of TNN-FDTR

To solve the aforementioned challenges, we apply the TNN structure to the FDTR-based reconstruction framework. The central idea is to couple the inverse network with a pretrained forward network, so that each reconstructed thermal-conductivity profile is checked by whether it can reproduce the input FDTR phase signal. In this way, the network is not trained only to match a labeled profile, but is also constrained by the physical forward response. This forward-consistency constraint helps rule out unphysical and signal-inconsistent solutions, thereby stabilizing inverse training and improving the robustness of depth-profile reconstruction.

The overall workflow of TNN-FDTR is illustrated in Fig. 2. TNN-FDTR consists of two major steps: dataset preparation and TNN training and validation. First, a synthetic dataset is generated by sampling a broad space of depth-dependent thermal-conductivity profiles using random combinations of basis functions, and the corresponding FDTR phase responses are computed using a multilayer heat transfer model. The dataset is then divided into training, validation, and test sets for model development; details are provided in the dataset preparation part of the Methods section. Next, a neural network is trained as a surrogate for the FDTR forward mapping and subsequently frozen. This forward surrogate is then coupled with an inverse network that reconstructs the depth-dependent thermal-conductivity profile $\kappa(z)$ together with the interfacial thermal conductance $G$ from the FDTR phase response. The Au-film thickness, thermal conductivity, volumetric heat capacity, and laser spot size are provided as experimentally determined auxiliary inputs. During training, the predicted profiles are passed through the frozen forward model to regenerate the corresponding phase responses, enabling the inverse model to be optimized with a composite loss function. This composite loss contains three terms: a reconstruction loss that penalizes the deviation between the predicted and labeled thermal-property profiles, a data-consistency loss that penalizes the mismatch between the input FDTR phase signal and the phase regenerated from the predicted profile through the frozen forward surrogate, and a smoothness regularization term that penalizes abrupt depth-to-depth variations in the reconstructed conductivity profile. Therefore, experimental data consistency is imposed by requiring each reconstructed profile to reproduce the measured phase response, whereas smoothness regularization suppresses artificial oscillations that may otherwise satisfy the phase signal but remain physically implausible. After training, the TNN can be used as a robust inverse model to extract depth-resolved thermal conductivity from surface-detected FDTR phase signals.

## Training and validation of TNN

Due to the forward-backward structure, the training of TNN is also in two major steps. First, a forward deep neural network (DNN) is trained as an efficient surrogate model $\mathcal{F}_s$ for FDTR measurements, which can not only accelerate the FDTR signal prediction, but also provide a differential mapping that allows gradient-based data consistency constraints in the later inverse model training process. Then the forward model $\mathcal{F}_s$ is frozen and the inverse model is trained to invert the integral heat conduction problem and obtain depth-resolved thermal conductivity.

The forward DNN contains four fully connected hidden layers, each with 128 neurons. A Gaussian Error Linear Unit (GELU) activation function[47] is applied after each hidden layer, and a linear output layer is used to produce continuous-valued phase predictions. The forward surrogate model $\mathcal{F}_S$ is used to predict thermal phase signals based on input parameters including modulation frequencies $\boldsymbol{\omega}$, thermal conductivity $\kappa(z)$, interface conductance with transducer $G$, and other experimental control parameters $\boldsymbol{\theta}$ such as laser spots and transducer parameters. Namely:

$$\boldsymbol{\phi}_S = \mathcal{F}_S(\kappa(z), G, \boldsymbol{\omega}, \boldsymbol{\theta}) \tag{8}$$

where $\boldsymbol{\phi}_S$ is the thermal phases predicted by the surrogate model. This forward surrogate is trained by minimizing the following loss function:

$$\mathcal{L}_f = \frac{1}{N_{tr}} \sum_{i=1}^{N_{tr}} \frac{1}{N_\omega} \left\| \boldsymbol{\phi}_S^{(i)} - \boldsymbol{\phi}^{(i)} \right\|_2^2 \tag{9}$$

where the superscript $i$ denotes the $i$-th data entry in the training dataset, and $N_{tr}$ is the training data size, $N_\omega$ is the length of the modulation frequency vector $\boldsymbol{\omega}$, and $\boldsymbol{\phi}$ is the theoretical phase calculated directly from the thermal transfer matrix model, see Methods for details.

After the forward surrogate is pretrained, its parameters are frozen when training the inverse model. The inverse DNN contains five fully connected hidden layers with 128 neurons per layer, with GELU activation applied after each hidden layer. The inverse model is denoted as $\mathcal{F}_S^{-1}$, which takes thermal phases $\boldsymbol{\phi}$, modulation frequencies $\boldsymbol{\omega}$, and control parameters $\boldsymbol{\theta}$ as inputs to calculate the thermal properties:

$$[\kappa_S(z), G_S] = \mathcal{F}_S^{-1}(\boldsymbol{\phi}, \boldsymbol{\omega}, \boldsymbol{\theta}) \tag{10}$$

Here, the subscript $S$ denotes calculated data by the DNN. The inverse DNN is thus optimized by minimizing a composite loss $\mathcal{L}_i$,

$$\mathcal{L}_i = \sigma_d + \alpha\sigma_c + \lambda R_s \tag{11}$$

where $\sigma_d$, $\sigma_c$ denote the root-mean-square errors with the supervised data, and the phase-data-consistency error; $R_s$ denotes the smoothness regularization term. $\alpha$ and $\lambda$ are hyperparameters controlling the relative weights of the latter two terms. The supervised data term $\sigma_d$ penalizes the discrepancy between the reconstructed thermal properties and the training ground truths:

$$\sigma_d^2 = \frac{1}{N_{tr}} \sum_{i=1}^{N_{tr}} \left( \frac{1}{d} \int_0^d \left| \kappa_{tr}^{(i)}(z) - \kappa_S^{(i)}(z) \right|^2 dz + \left( G_{tr}^{(i)} - G_S^{(i)} \right)^2 \right) \tag{12}$$

To mitigate the nonunique correspondence between $\kappa(z)$ and $\phi$, we feed the thermal properties $[\kappa_S(z), G_S]$ to the pre-trained forward surrogate DNN $\mathcal{F}_S$, and compare the recomputed thermal phases with the original training data. Therefore, we introduce a data-consistency loss:

$$\sigma_c^2 = \frac{1}{N_{tr}} \sum_{i=1}^{N_{tr}} \frac{1}{N_\omega} \left\| \boldsymbol{\phi}_{tr}^{(i)} - \mathcal{F}_S \left( \kappa_S^{(i)}(z), G_S^{(i)}, \boldsymbol{\omega}, \boldsymbol{\theta}^{(i)} \right) \right\|_2^2 \tag{13}$$

In Supplementary Note S1, we mathematically showed that incorporating the data-consistency term effectively shrinks the admissible solution set, constraining reconstructions toward the ground-truth profiles with the ability of forward surrogate. As a result, the inverse model is more stable during training and exhibits improved accuracy. We will also show later how this data-consistency term helps to improve the reconstruction performance.

Finally, an L1-norm smoothness regularization is imposed to rule out unphysical fluctuations:

$$R_s = \frac{1}{N_{tr}} \sum_{i=1}^{N_{tr}} \frac{1}{d} \int_0^d \left| \frac{\partial}{\partial z} \kappa_S^{(i)}(z) \right| dz \tag{14}$$

To assess the effect of the forward data-consistency constraint, we compare an inverse-only DNN ($\alpha = 0$) with the proposed TNN ($\alpha = 1$) under otherwise identical training conditions. Both models share the same inverse-network architecture, training/validation/test datasets, depth discretization, normalization procedure, optimization settings, and phase-noise level. The inverse-only DNN therefore serves as the standard DNN baseline, with the forward data-consistency constraint being the only additional constraint introduced. The training behavior and reconstruction performance of both models are systematically compared in the following section. $\lambda = 1$ is used throughout this work. The L1-norm penalty on the depth gradient of $\kappa(z)$ acts as a one-dimensional total-variation-type regularization and suppresses rapid depth-to-depth unphysical fluctuations. The forward and inverse networks are trained separately using the Adam optimizer with learning rates of 0.0005 and 0.0001, respectively. Early stopping with a patience of 50 epochs is applied based on validation RMSE. The best-performing checkpoint is selected according to validation performance. The training is performed on a high-performance computing node with 104 CPU cores (Intel Xeon Platinum 8473C) and is completed within several minutes.

## Validation and Testing Performance of TNN

We first assess the performance of the forward surrogate network, which plays a central role in enabling efficient inverse reconstruction. The training and validation losses of the forward surrogate as a function of epoch are shown in Fig. 3(a). Both the training loss (blue line) and validation loss (red line) exhibit a rapid decrease within the first 20 epochs, indicating fast convergence. The curves subsequently plateau and converge to a negligible error level (< 1.2 %), validating the high fidelity of the forward surrogate model without overfitting.

This performance is further corroborated by the test-set normalized phase RMSE distribution shown in Fig. 3(b). The phase RMSE is defined as the root-mean-square error between the phase vectors predicted by the forward surrogate and ground-truth FDTR phase vectors across all modulation frequencies, demonstrating a remarkably low mean error of 0.81%. A representative conductivity profile and its corresponding phase prediction are shown in Fig. S1 in Supplementary Note S2. The trained forward DNN is much faster than the transfer matrix model. For each $\kappa(z)$ profile, predicting the phase requires ~0.2 ms using the trained forward DNN, while the conventional thermal transfer matrix model takes ~0.3 s under the same conditions. This efficient and differentiable forward surrogate is subsequently incorporated into the TNN with its weights frozen, enabling the inverse network to enforce phase-data consistency during training.

We next evaluate the inverse reconstruction fidelity in the thermal-conductivity space to validate the feasibility of the TNN-FDTR framework. The reconstructed $\kappa(z)$ profiles are compared with the corresponding ground-truth profiles using quantitative metrics including RMSE and $R^2$ for both the training and independent test datasets[48]. The mean $\kappa(z)$-RMSE values are 11.2 and 11.4 W $m^{-1}$ $K^{-1}$ for the training and independent test datasets, respectively, with corresponding $R^2$ values of 0.9651 and 0.9634. These results demonstrate that the trained TNN can recover the dominant depth-dependent thermal-conductivity variations with consistent performance. The corresponding profile-wise RMSE distributions are provided in Supplementary Note S3.

To understand the effect of introducing the data-consistency constraint during inverse training, we compare the training behavior and performance of the inverse DNN with $\alpha = 0$ (inverse-only model) and $\alpha = 1$ (TNN). Figure 4(a) shows the evolution of training and validation losses for both cases. With the inverse-only model $(\alpha = 0)$, the validation loss exhibits pronounced high-frequency oscillations, reflecting gradient conflicts arising from the ill-posed nature of the FDTR inverse problem. Incorporating the data-consistency constraint $(\alpha = 1)$ in the TNN model substantially suppresses these oscillations, indicating more stable optimization and improved training robustness.

We further evaluate the phase-response consistency by calculating the normalized RMSE between the ground-truth FDTR phase response and the phase response regenerated from the reconstructed thermal property. The test-set RMSE histograms are shown in Fig. 4(b). The mean phase RMSE decreases from 3.01% for the inverse-only model $(\alpha = 0)$ to 0.49% for the TNN model $(\alpha = 1)$. Notably, nearly all test samples achieve phase RMSE below 3% when $\alpha = 1$, whereas a non-negligible fraction exceed 3% for the inverse-only model $(\alpha = 0)$. These results demonstrate that enforcing data-consistency improves both stability and robustness.

We also calculate the mean absolute percentage error (MAPE)[48] between the reconstructed and ground-truth $\kappa(z)$ profiles to quantify the inverse reconstruction fidelity directly in the thermal-conductivity space. For the independent test set, the mean MAPE decreases from 20.65% for the standard inverse DNN to 15.55% for the TNN, corresponding to a 24.7% reduction in the average relative reconstruction error. Meanwhile, the standard deviation of MAPE across the test samples decreases from 25.02% to 14.79%, indicating more stable reconstruction performance across the different parameter combinations represented in the test dataset. These results demonstrate that introducing the forward data-consistency constraint improves both the accuracy and robustness of the reconstructed thermal-conductivity profiles. A detailed benchmark against the standard DNN, along with KRR, is provided in Supplementary Note S4.

## Reconstruction Performance of TNN-FDTR

To demonstrate the versatility of the proposed framework, we applied the trained data-constrained TNN to reconstruct a diverse set of synthetic thermal conductivity depth profiles from the test dataset. Representative uncertainty-aware reconstruction results are shown in Fig. 5. The model successfully captures a wide variety of profile shapes, including a monotonic increase with depth in Fig. 5(a), a decreasing profile distribution in Fig. 5(b), and a pronounced U-shaped distribution in Fig. 5(c) and Fig. 5(d), spanning a broad range of thermal conductivity values. The reconstructed profiles capture the major depth-dependent trends and characteristic features of the ground-truth profiles, although local deviations remain in some depth regions. Overall, the results demonstrate that TNN-FDTR can recover the dominant depth-dependent variations in thermal conductivity.

We also examined the applicability of TNN-FDTR to more complex thermal-conductivity profiles through additional synthetic tests on film/substrate and superlattice-like structures, with detailed results provided in Supplementary Note S5.

## Application to Ion-Irradiated Silicon Carbide

We finally apply the proposed TNN-FDTR framework to characterize the depth-dependent thermal transport in SiC samples subjected to $He^{2+}$ irradiation at a fluence of $1 \times 10^{17}$ ions·$cm^{-2}$ and subsequent annealing[49]. Details of the irradiation, annealing, and FDTR measurements are provided in methods. To investigate the structural changes in SiC after irradiation and annealing, we characterized the material using TEM images of cross-sections from focused ion beam (FIB) slices in both the as-irradiated and annealed states. Low-magnification TEM images were used to determine the depth extent of the damaged region, while high-resolution TEM (HRTEM) imaging was employed to resolve irradiation-induced lattice disorder and defect structures and to evaluate their recovery after annealing. All HRTEM measurements were performed using a Tecnai G2 F30 microscope.

The measured phase signal and experimental parameters of as-irradiated, and annealed SiC are fed into the trained inverse model, and the experimental and reconstructed phase signals are presented in Fig. S5 of Supplementary Materials Note S6. The mean error between the reconstructed and experimental phase signals is below 1°, demonstrating the flexibility and accuracy of our TNN-FDTR method for experimental inversion.

Figure 6(a) presents the reconstructed depth-dependent thermal-conductivity profile of the as-irradiated SiC sample, together with the SRIM-simulated irradiation damage and $He^{2+}$ concentration profiles after correction. The reconstructed profile shows a broad region of strongly suppressed thermal conductivity, with a minimum value of approximately 5 $W\ m^{-1}\ K^{-1}$, followed by rapid recovery toward the bulk value with increasing depth. Notably, the low-$\kappa$ region is spatially correlated with the subsurface damage region predicted by SRIM. This structural correspondence is further verified by the cross-sectional TEM image in Fig. 6(b). The TEM image identifies a buried damage band at a depth of ~1.2 μm with a width of ~200 nm, which indicates enlarged He bubble region[49]. The experimentally observed damage region thus shows spatial agreement with the low-$\kappa$ region reconstructed by TNN-FDTR.

The local HRTEM observations further support this depth correspondence as shown in Fig. 7. In Region I, located before the damage band, the lattice retains crystallinity but contains abundant point defects and local disorder induced by $He^{2+}$ implantation. This region corresponds to the relatively low and nearly flat thermal conductivity preceding the damage band. In Region II, located within the buried damage band, the lattice becomes largely amorphous-like, consistent with the region of enlarged He bubbles reported previously[49]. This region coincides with the strongest suppression in the reconstructed thermal-conductivity profile[50]. In Region III, located beyond the irradiation-affected zone, clear lattice fringes and sharp FFT spots indicate a well-preserved crystalline structure. This structurally intact region corresponds to the recovery of the reconstructed thermal conductivity toward the intrinsic value of pristine SiC. Overall, the reconstructed $\kappa$ profile is spatially consistent with the experimentally observed structural evolution, demonstrating that TNN-FDTR can resolve the depth location and extent of irradiation-induced thermal degradation in SiC.

Figure 8(a) shows that the depth-dependent thermal conductivity recovers substantially after annealing, but the recovery is spatially nonuniform. Compared with the as-irradiated state, the annealed sample exhibits a pronounced increase in thermal conductivity over a broad subsurface region, whereas a residual suppression remains near the buried damage band. This trend is consistent with the cross-sectional TEM image in Fig. 8(b), which shows that the damage band persists after annealing and defines three representative regions for local structural analysis. The HRTEM images and corresponding FFT patterns in Fig. 9 further clarify the origin of this nonuniform recovery. In Region I’, located before the damage band, the lattice exhibits a low-defect crystalline structure with a relatively sharp FFT pattern, indicating that most irradiation-induced point defects in this region have been removed by annealing. This defect recovery is consistent with the strong increase in reconstructed thermal conductivity before the damage band. In Region II’, within the damage band, the damage band remains structurally heterogeneous after annealing. Although some portions of the damaged lattice recover toward a more crystalline state, other regions still retain amorphous-like features, likely associated with defect clustering or residual He-bubble-related damage[51,52]. These residual amorphous regions are expected to continue strongly scattering phonons, thereby maintaining a locally suppressed thermal conductivity despite partial recrystallization. In Region III’, beyond the damage band, the lattice appears crystalline, with well-defined FFT spots, consistent with recovered thermal conductivity approaching that of pristine SiC. Taken together, these observations indicate that annealing substantially restores thermal transport in the subsurface region outside the damage band through defect recovery and recrystallization, while residual disorder within the buried damage band continues to suppress the local thermal conductivity. The combined TNN-FDTR reconstruction and microscopy analysis therefore resolve not only the overall recovery of thermal transport after annealing, but also its spatial correlation with residual irradiation-induced structural heterogeneity.

The reconstructed thermal-conductivity degradation and its recovery after annealing are consistent with previous studies of irradiated SiC. At a He-ion fluence of $1 \times 10^{17}$ ions·$cm^{-2}$, previous measurements reported a reduction in thermal conductivity from approximately 190 to 6.51 W $m^{-1}$ $K^{-1}$, comparable to the minimum value of 5 W $m^{-1}$ $K^{-1}$ reconstructed here[53]. Previous post-irradiation annealing studies further reported recovery of thermal transport accompanying defect recovery, consistent with the increase in $\kappa(z)$ observed after annealing in the present work[54,55]. These experimental results provide independent support for the irradiation-induced conductivity suppression and the thermal-transport recovery observed after annealing in the present reconstruction.

The depth-resolving capability of TNN-FDTR is fundamentally limited by the frequency-dependent thermal sensing depth[40,41], which is jointly governed by the modulation frequency, material thermal properties, and finite laser spot size. In the present experiment, the modulation frequency spans 0.05-20 MHz, with an RMS laser spot radius of approximately 2.8 μm. At high modulation frequencies, the sensing depth closely follows the one-dimensional thermal penetration depth, and the minimum thermal penetration depth provides a characteristic length scale for estimating the near-surface depth resolution. At lower frequencies, radial heat spreading becomes increasingly important, limiting the maximum useful sensing depth to a scale comparable to the laser spot radius. To assess these limitations under the present experimental conditions, we calculated the depth- and frequency-dependent phase sensitivity of the reconstructed SiC profiles. Detailed results are provided in Supplementary Note S7. The results show that the major reconstructed features lie within depth regions with appreciable FDTR phase sensitivity, supporting the reasonableness of the reconstruction. Synthetic depth-shift tests further demonstrate that changes in the depth of the conductivity minimum produce distinguishable FDTR phase responses (Supplementary Note S8 and Fig. S8).

## Discussion

In summary, we have developed a tandem neural-network-enhanced frequency-domain thermoreflectance framework for nondestructive reconstruction of depth-resolved thermal conductivity in inhomogeneous materials. The central advance of this work is the integration of an inverse reconstruction network with a pretrained forward FDTR surrogate, which imposes experimental data consistency on the reconstructed profiles. Together with smoothness regularization, this tandem design suppresses signal-inconsistent and physically implausible solutions, thereby mitigating the ill-posedness of FDTR-based depth inversion. Compared with an inverse-only model, the proposed TNN-FDTR framework exhibits more stable training behavior and substantially improved fidelity to the measured phase response.

The capability of the framework was first validated using synthetic depth-dependent thermal-conductivity profiles spanning diverse functional forms and conductivity ranges, demonstrating that TNN-FDTR can recover the major features of unknown profiles without prescribing their analytical shapes. We further applied the method to $He^{2+}$-irradiated SiC and resolved a buried region of strongly suppressed thermal conductivity that agrees with SRIM-predicted damage distributions and TEM/HRTEM observations of irradiation-induced disorder. After annealing, the reconstructed profiles reveal spatially nonuniform thermal recovery: conductivity is substantially restored outside the buried damage band, whereas residual suppression persists within the damage band due to incomplete recrystallization and remaining structural heterogeneity. These results establish TNN-FDTR as a quantitative approach for tracking the depth-dependent evolution of thermal transport associated with buried damage and defect recovery. By converting surface-detected FDTR phase signals into physically constrained depth profiles, this work extends pump-probe thermoreflectance from near-surface property measurement toward nondestructive, depth-resolved thermal characterization. The approach is broadly applicable to materials and devices with buried thermal heterogeneity, including ion-implanted semiconductors, radiation-exposed ceramics, graded thermal barriers, and other functional materials in which depth-dependent defects or microstructures govern thermal performance.

# Methods

## Thermal Phase Calculations

To compute thermal phase signals of FDTR when the sample substrate has non-homogeneous thermal conductivity $\kappa(z)$, we discretize the sample into a large number $N$ of layers, and each layer is considered homogeneous. The total transfer matrix is therefore:

$$M[\kappa(z)] = T_N T_{N-1} \ldots T_2 T_1 \tag{15}$$

In our work, we take $N = 101$ for generating the training data, which is large enough to ensure convergence. In the main text, we have shown that as $N \to \infty$, the total transfer matrix can be represented in a path-integral formalism. The Au transducer layer can also be represented as a transfer matrix; therefore we have:

$$\begin{bmatrix} \theta_b \\ Q_b \end{bmatrix} = M[\kappa(z)] T_G T_{Au} \begin{bmatrix} \theta_0 \\ Q_0 \end{bmatrix} = \begin{bmatrix} M_{11} & M_{12} \\ M_{21} & M_{22} \end{bmatrix} \begin{bmatrix} \theta_0 \\ Q_0 \end{bmatrix} \tag{16}$$

where $T_G$ is the transfer matrix of the interface:

$$T_G = \begin{bmatrix} 1 & -1/G \\ 0 & 1 \end{bmatrix} \tag{17}$$

Using adiabatic boundary conditions at the bottom surface, the thermal response to a point heater, *i.e.,* the Green’s function is simply:

$$\mathcal{G}(\omega, \xi) = -M_{22}/M_{21} \tag{18}$$

In FDTR, both the pump and the probe beams have the Gaussian profile, then the complex thermal response is calculated by integrating the Green’s function over the laser profile:

$$H(\omega) = \int_0^\infty \mathcal{G}(\omega, \xi) \cdot \exp\left[-\frac{w^2 \xi^2}{4}\right] \xi d\xi \tag{19}$$

where $w^2 = \left(w_{pump}^2 + w_{probe}^2\right)/2$ is the mean-squared radii of the pump and probe beams. Finally, the thermal phase is calculated as:

$$\phi(\omega) = \text{atan}(\text{Im}[H(\omega)] / \text{Re}[H(\omega)]) \tag{20}$$

## Sample preparation and measurement details

Commercial 3C-SiC wafers were purchased from Rohm & Haas. Ion irradiation is performed at the Shanghai Institute of Applied Physics, Chinese Academy of Sciences, using a 4 MV Pelletron accelerator. The samples are irradiated with 400 keV $He^{2+}$ ions at 1023 K to fluences of $1 \times 10^{17}$ $ions \cdot cm^{-2}$. After irradiation, each SiC sample is cut into two pieces. One piece is kept in the as-irradiated state, and the other piece is annealed in an $N^2$ atmosphere at 1000 ℃ for approximately 30 min. FDTR measurements are then performed on the pristine, as-irradiated, and annealed SiC samples. The root-mean-square (RMS) laser spot radius is approximately 2.8 μm in the experiment and the modulated frequency is chosen to 0.05-20 MHz. The thickness of the Au transducer layer is measured using a stylus profilometer, and its electrical resistivity is determined by a four-point probe and converted to thermal conductivity using the Wiedemann–Franz relation.

## Dataset Preparation

A synthetic dataset is constructed to span a wide space of physically plausible depth-dependent thermal conductivity profiles. Each profile is constructed by mixing one to three basic functions selected from a library of representative forms, including linear, hyperbolic, logarithmic, parabolic, exponential, and asymmetric Gaussian-valley functions. This flexible representation enables the dataset to capture a broad range of spatially varying thermal-property distributions encountered in inhomogeneous materials. After normalization, each mixed profile is mapped onto sample-specific conductivity bounds, with the upper bound drawn log-uniformly from 40–400 W $m^{-1}$ $K^{-1}$ to cover multiple orders of magnitude and lower bound set to a random ratio between 0.005 and 0.5 of the upper bound. In this work, the reconstruction depth is set equal to the root-mean-square (RMS) laser spot radius, as discussed in Supplementary Note S7. Two classes of profiles are considered. In the first class, the thermal conductivity gradually recovers to a homogeneous bulk region, with the recovery depth varied among samples and the transition to the bulk value constructed smoothly to avoid artificial discontinuities. In the second class, the thermal conductivity varies continuously throughout the full reconstruction domain without reaching a constant plateau. The generated profiles are also scaled along the depth axis accordingly. These strategies enhance dataset diversity of thermal-conductivity values across the generated profiles. In addition, the interfacial thermal conductance $G$ and other experimental parameters are randomly sampled within physically reasonable ranges consistent with the FDTR measurements. Using these settings, we generate a total dataset of $N_d$=100,000 synthetic depth-dependent thermal conductivity profiles.

For each generated thermal conductivity profile $\kappa(z)$, the corresponding FDTR phase signal $\phi(\omega)$ is calculated by the equation (20). To emulate experimental conditions, 1% Gaussian noise is added to the phase signals, enabling the network to learn robust inverse mappings from noisy FDTR measurements. The total dataset is therefore written as $\mathcal{D} = \{\kappa(z)^{(\boldsymbol{i})}, G^{(i)}, \boldsymbol{\theta}^{(\boldsymbol{i})}, \boldsymbol{\phi}^{(\boldsymbol{i})}\}_{i=1}^{N_d}$. For both the forward surrogate and the inverse model, the dataset is randomly split into training, validation, and test sets with an effective ratio of 72%/8%/20%. All features are normalized using a MinMaxScaler in Python[56], with the scaling parameters fitted on the training set and applied to the validation and test sets.

## Sensitivity analysis

To evaluate parameter cross-talk in the FDTR phase response, the normalized phase sensitivity to a parameter $\beta$ is defined as

$$S_\beta = \frac{\partial ln|\phi|}{\partial ln\beta} \tag{21}$$

where $\phi$ is the FDTR phase at a given modulation frequency. The frequency-dependent sensitivities are calculated for the interfacial thermal conductance $G$, Au-film thickness $h_{Au}$, Au thermal conductivity $\kappa_{Au}$, Au volumetric heat capacity $C_{Au}$, laser spot radius $w$, Sample volumetric heat capacity $C$ and sample thermal conductivity $\kappa$. The sensitivity map is shown as figure S9 on the Supplementary Note S9. Overlapping non-negligible sensitivities indicate that the measured FDTR phase is simultaneously influenced by multiple parameters and therefore reveal the potential for parameter cross-talk.

To further quantify how uncertainties in these parameters are coupled to the reconstructed thermal conductivity, the Pearson correlation coefficient between each uncertain parameter $\beta$ and the reconstructed overall thermal conductivity is calculated from the Monte Carlo ensemble as

$$\rho[\beta, \kappa(z)] = \frac{Cov[\beta, \kappa(z)]}{\sigma_\beta \sigma_{\kappa(z)}} \tag{22}$$

where $Cov[\beta, \kappa(z)]$ is the covariance between $\beta$ and the reconstructed thermal conductivity, and $\sigma_\beta$ and $\sigma_{\kappa(z)}$ are their corresponding standard deviations. The resulting correlation coefficients are summarized in Table S2 in Supplementary Note S9. The transducer-related parameters exhibit relatively weak correlations with the reconstructed thermal conductivity, whereas $G$ shows the strongest residual correlation in both the as-irradiated and annealed samples. This indicates that the $G$–$\kappa(z)$ trade-off represents the dominant parameter coupling under the considered experimental uncertainties.

The depth-dependent phase sensitivity of FDTR is characterized by the normalized phase sensitivity to the thermal conductivity of the *i*-th depth interval $\kappa(z_i)$, which is defined as

$$S_{\kappa(z_i)}(f) = \frac{\partial \ln|\phi(f)|}{\partial \ln \kappa(z_i)} \tag{23}$$

where $\phi(f)$ is the FDTR phase at modulation frequency $f$, and $\kappa(z_i)$ is the thermal conductivity of the $i$-th depth interval. The sensitivity is numerically evaluated by independently perturbing $\kappa(z_i)$ by 0.1% while keeping all other thermal and experimental parameters unchanged. This procedure is repeated for all depth intervals and modulation frequencies to construct the depth- and frequency-resolved phase-sensitivity maps. Detailed results for the as-irradiated and annealed SiC samples are provided in figure S7 of Supplementary Note S7.

## Uncertainty analysis

The reconstruction uncertainty is estimated by propagating measurement noise in the FDTR phase signal and uncertainties in the auxiliary experimental parameters through the trained TNN-FDTR model using the Monte Carlo (MC) method[57], as illustrated in Fig. 10. Starting from the measured phase response and other experimental parameter sets, we generate $N_{MC}$ perturbed realizations by randomly sampling the phase signal and each auxiliary experimental parameter from Gaussian distributions centered at their nominal values, with standard deviations determined from their prescribed relative uncertainties. For each Monte Carlo realization, the perturbed inputs are processed by the trained inverse model to simultaneously reconstruct the interfacial thermal conductance $G$ and the complete depth-dependent thermal-conductivity profile $\kappa(z)$. Repeating this procedure generates joint ensembles of $G$ and $\kappa(z)$, thereby retaining their coupled statistical variations during uncertainty propagation. For $\kappa(z)$, the reconstructed values at each depth are used to determine the corresponding 95% confidence interval, resulting in a depth-dependent uncertainty band rather than a single global uncertainty for the entire profile. Similarly, the reconstructed $G$ values are used to determine their distribution and 95% confidence interval. The detailed Monte Carlo distributions of the reconstructed $G$ for the experimentally measured as-irradiated and annealed SiC samples are provided in Supplementary Note S10.

In this work, the number of Monte Carlo samples is set to $N_{MC} = 1000$. We assume an absolute phase-noise standard deviation of $0.1^\circ$ for the measured phase signal[42], relative uncertainties of 3% for the volumetric heat capacities of the Au film $C_{Au}$ and the sample $C$, 4% for the laser spot size $w$, 5% for the Au film thickness $d_{Au}$, and 10% for the thermal conductivity of the Au film $\kappa_{Au}$[57]. An additional Monte Carlo analysis was performed using a larger absolute phase-noise standard deviation of $0.3^\circ$, while keeping all other experimental-parameter uncertainties unchanged, to evaluate the robustness of the reconstruction under increased phase noise. The corresponding reconstructed $\kappa(z)$ profiles and their 95% confidence intervals are presented in Fig. S12 of Supplementary Note S12.

## Data Availability

The data that support this work can be found in the manuscript, its Supplementary Information and https://github.com/Yang-hao-bo/TNN-FDTR. Additional data are not publicly available due to their use in ongoing research but are available from the corresponding author on reasonable request.

## Code Availability

The code generated and/or analyzed during the current study are not publicly available due to their use in ongoing research but are available from the corresponding author on reasonable request.

## Acknowledgements

The authors thank the Analytical and Testing Center of Huazhong University of Science and Technology for assistance with focused ion beam (FIB) sample preparation and transmission electron microscopy (TEM) characterization.

## Funding

This work was supported by the National Key R&D Program of China (Grant No. 2022YFA1203100, to X.Q.) and the National Natural Science Foundation of China (Grant Nos. U25D9006, to X.Q., and T2588301, to R.Y.).

## Competing Interests

The authors declare no competing financial or non-financial interests.

## Author contributions

X.Q. and R.Y. conceived and supervised this work; H.Y. and X.Q. wrote the initial manuscript; H.Y. and X.Q. performed formal analysis, H.Y. and Y.Y. did the measurements; J.Z. , J.Y. and J.L. helped prepare samples; all authors participated in the discussion and manuscript text revision.

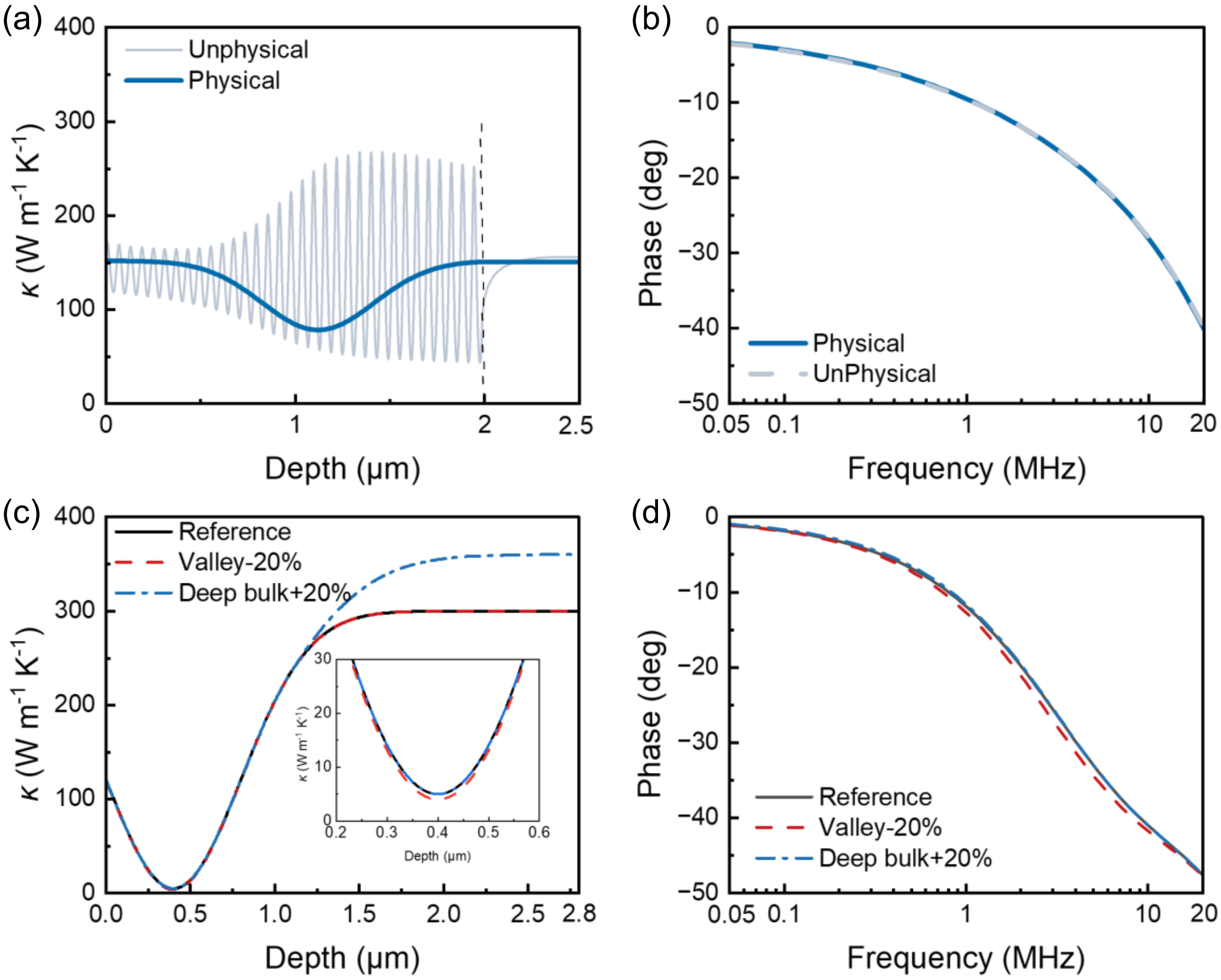

**Figure 1. Illustration of the ill-posedness and nonuniform depth sensitivity in FDTR-based reconstruction of depth-dependent thermal conductivity.** (a) Comparison between a physically plausible depth-dependent thermal-conductivity profile (dark-blue solid line) and an oscillatory profile containing unphysical fluctuations (light-blue solid line). (b) Almost identical FDTR phase signal calculated using the two $\kappa(z)$ profiles in (a), shown as dark-blue solid and light-blue dashed lines, respectively. (c) A reference thermal-conductivity profile (black solid line) and two perturbed profiles obtained by reducing the conductivity in the valley region by 20% (red dashed line) and increasing the conductivity (blue dash-dotted line) in the deep bulk region by 20%, respectively. The inset highlights the perturbation around the conductivity minimum. (d) FDTR phase responses corresponding to the three profiles in (c).

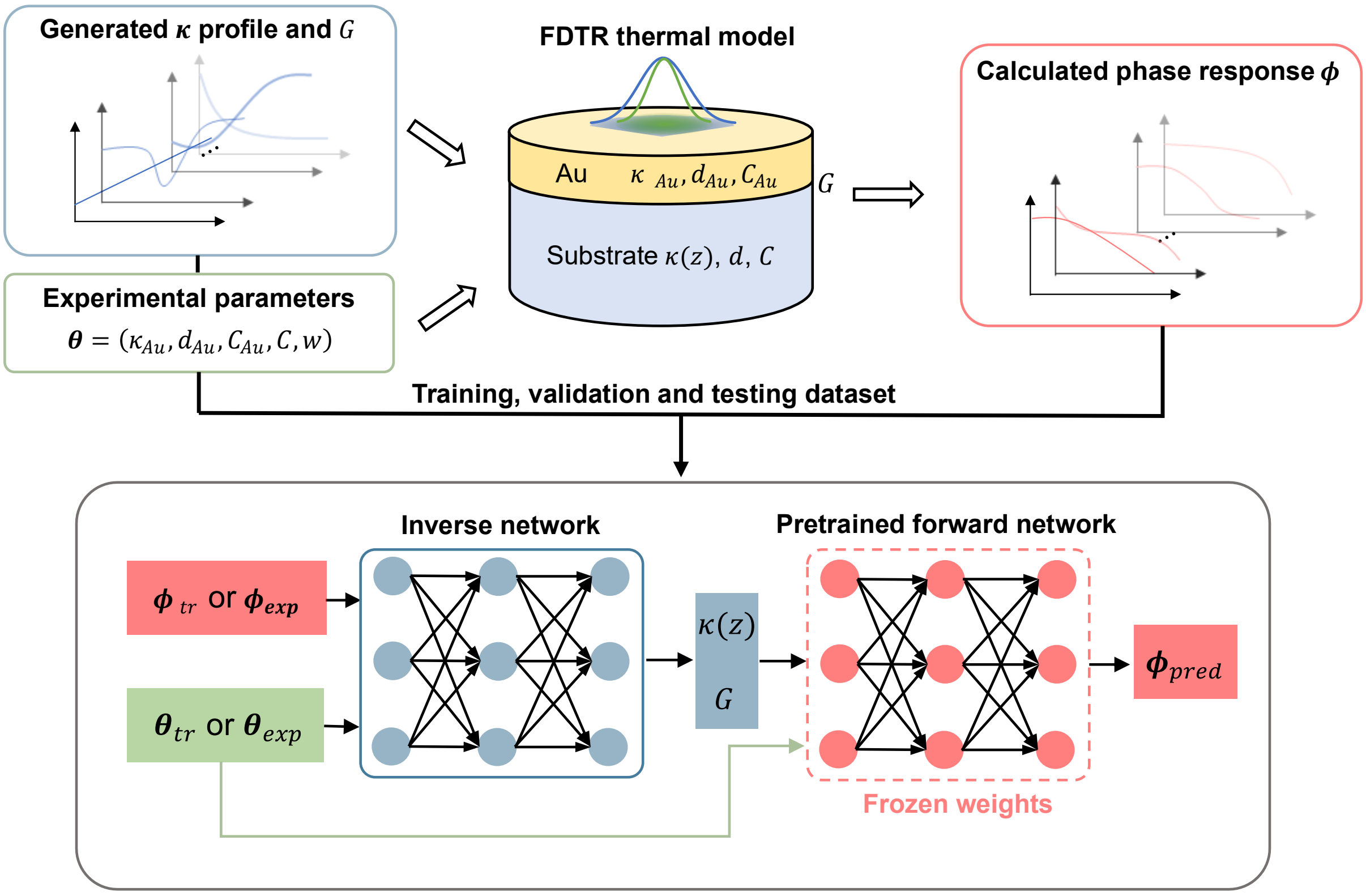

**Figure 2. Schematic of the TNN-FDTR architecture for depth-resolved thermal-property reconstruction from FDTR signals.** Synthetic thermal-conductivity profiles and experimental parameters are passed through the frequency-domain thermoreflectance (FDTR) thermal model to generate training, validation, and test data. The inverse network reconstructs the depth-dependent thermal conductivity $\kappa(z)$ and interfacial thermal conductance $G$ from the phase response $\phi$ and auxiliary parameters $\theta$. The pretrained forward network, whose weights keep frozen, regenerates the phase response from these reconstructed properties to impose data consistency during tandem neural network (TNN) training. Here, $z$ is depth; $\kappa_{Au}$, $d_{Au}$, and $C_{Au}$ are the gold (Au) transducer thermal conductivity, thickness, and volumetric heat capacity, respectively; $C$ is the substrate volumetric heat capacity; and $w$ is the root-mean-square laser spot radius. The subscripts tr, exp, and pred denote training data, experimental data, and predicted data, respectively.

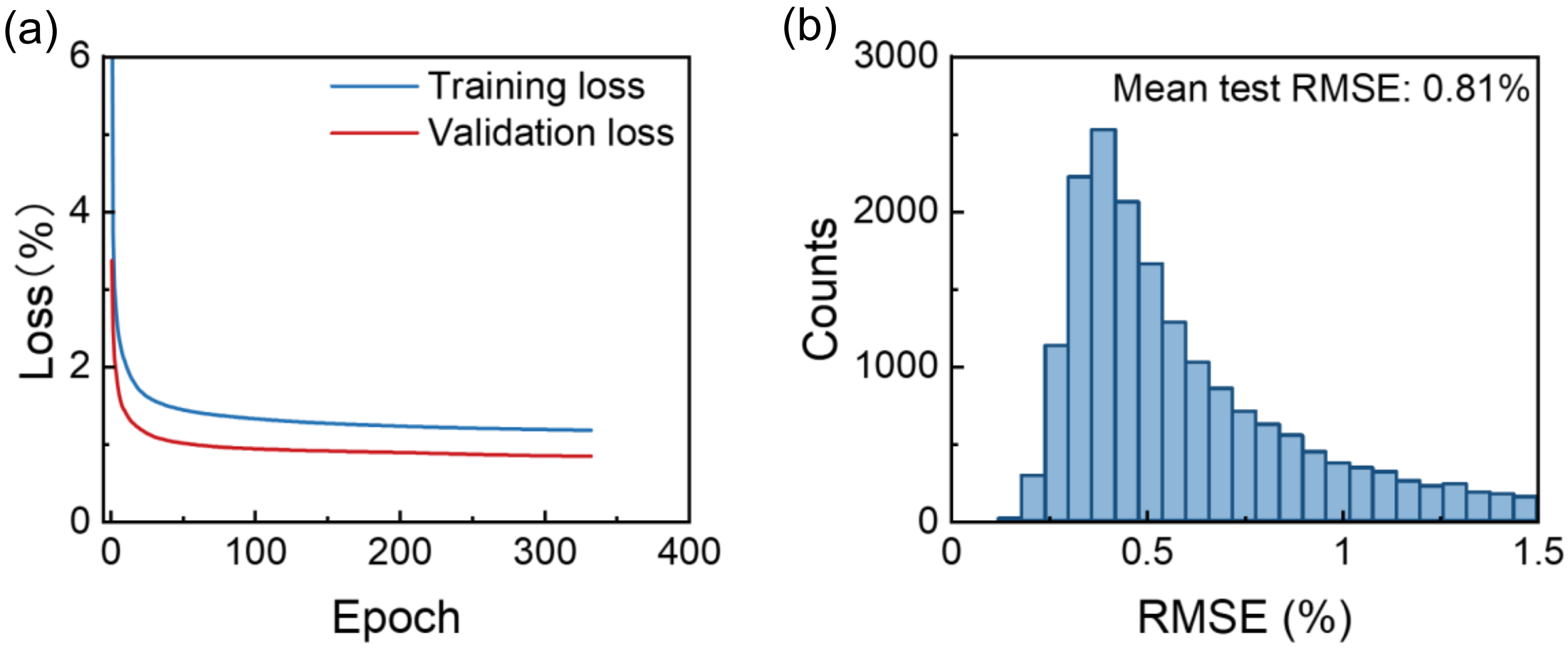

**Figure 3. Validation of the forward surrogate.** (a) Training loss (blue solid line) and validation loss (red solid line) versus epoch for the forward DNN. (b) Normalized test-set phase RMSE of the forward surrogate relative to the multilayer heat-transfer model. Blue bars show the number of test samples in each error bin

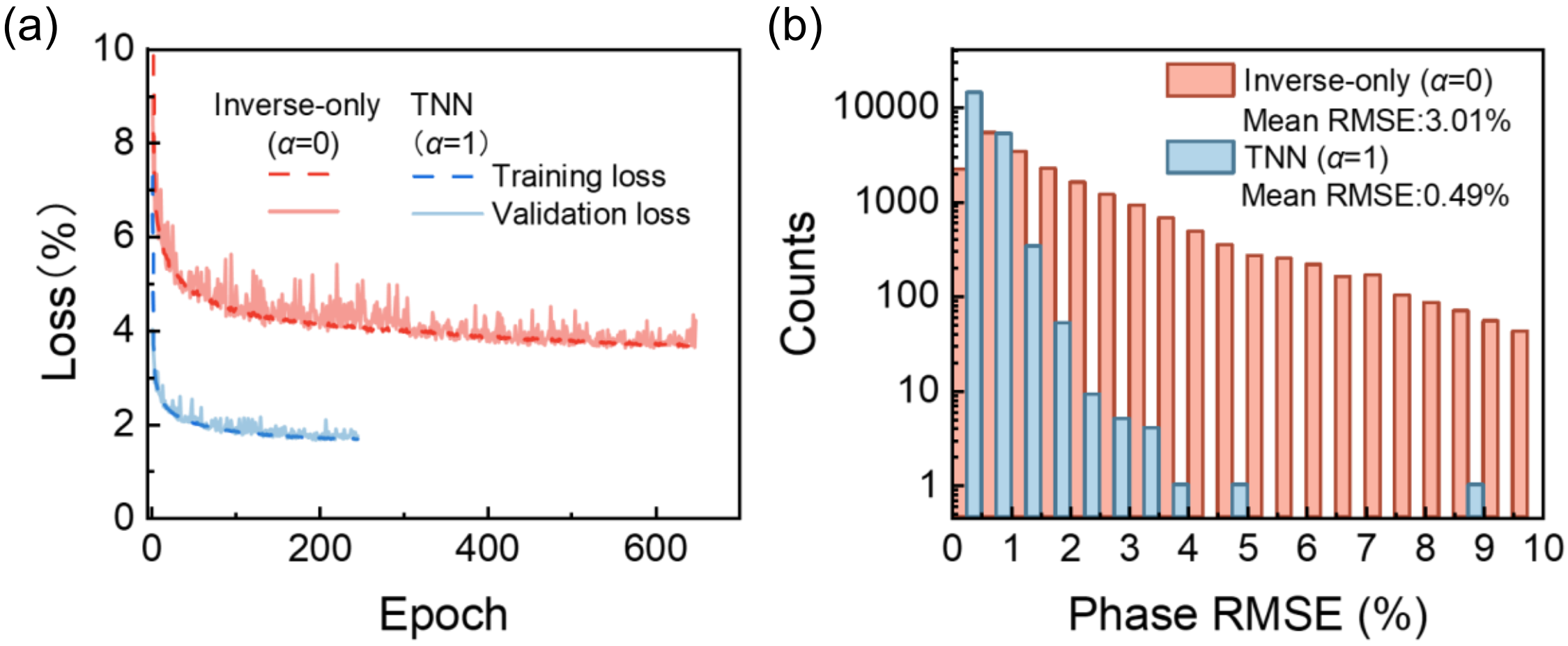

**Figure 4. Impact of the data-consistency loss.** (a) Training and validation losses versus epoch for the inverse DNN with inverse-only model ($\alpha = 0$) and TNN model ($\alpha = 1$). Red dashed and pink solid lines represent the training and validation losses of the inverse-only model, respectively; dark-blue dashed and light-blue solid lines represent the corresponding losses of the TNN. (b) Test-set phase RMSE distributions for inverse-only model ($\alpha = 0$) and TNN model ($\alpha = 1$), where the phase RMSE is computed between the ground-truth phase response and the phase response regenerated from the reconstructed thermal-property profile through the pretrained forward surrogate. The mean errors are 3.01% and 0.49% for the inverse-only model and TNN, respectively.

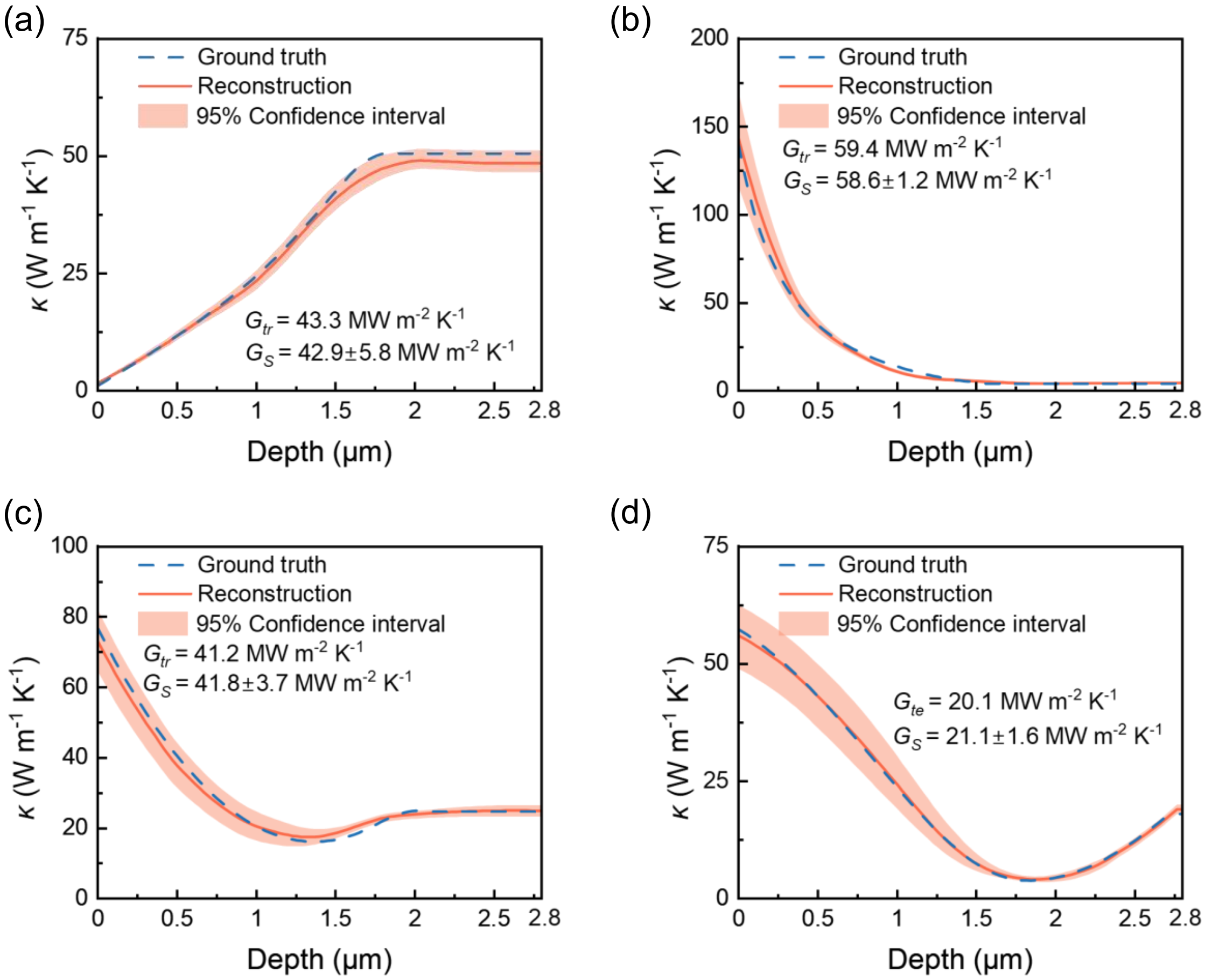

**Figure 5. Representative depth-resolved thermal conductivity and interfacial thermal conductance inversion reconstruction.** Representative synthetic test cases are shown for (a) a monotonic increase in thermal conductivity with depth, (b) a decreasing profile distribution, and (c,d) a pronounced U-shaped distribution. Blue dashed lines show the ground-truth profiles, orange solid lines show the reconstructions, and light-orange shaded regions indicate the 95% confidence intervals. Here, $G_{te}$ and $G_S$ denote the test-set ground-truth and reconstructed interfacial thermal conductances, respectively.

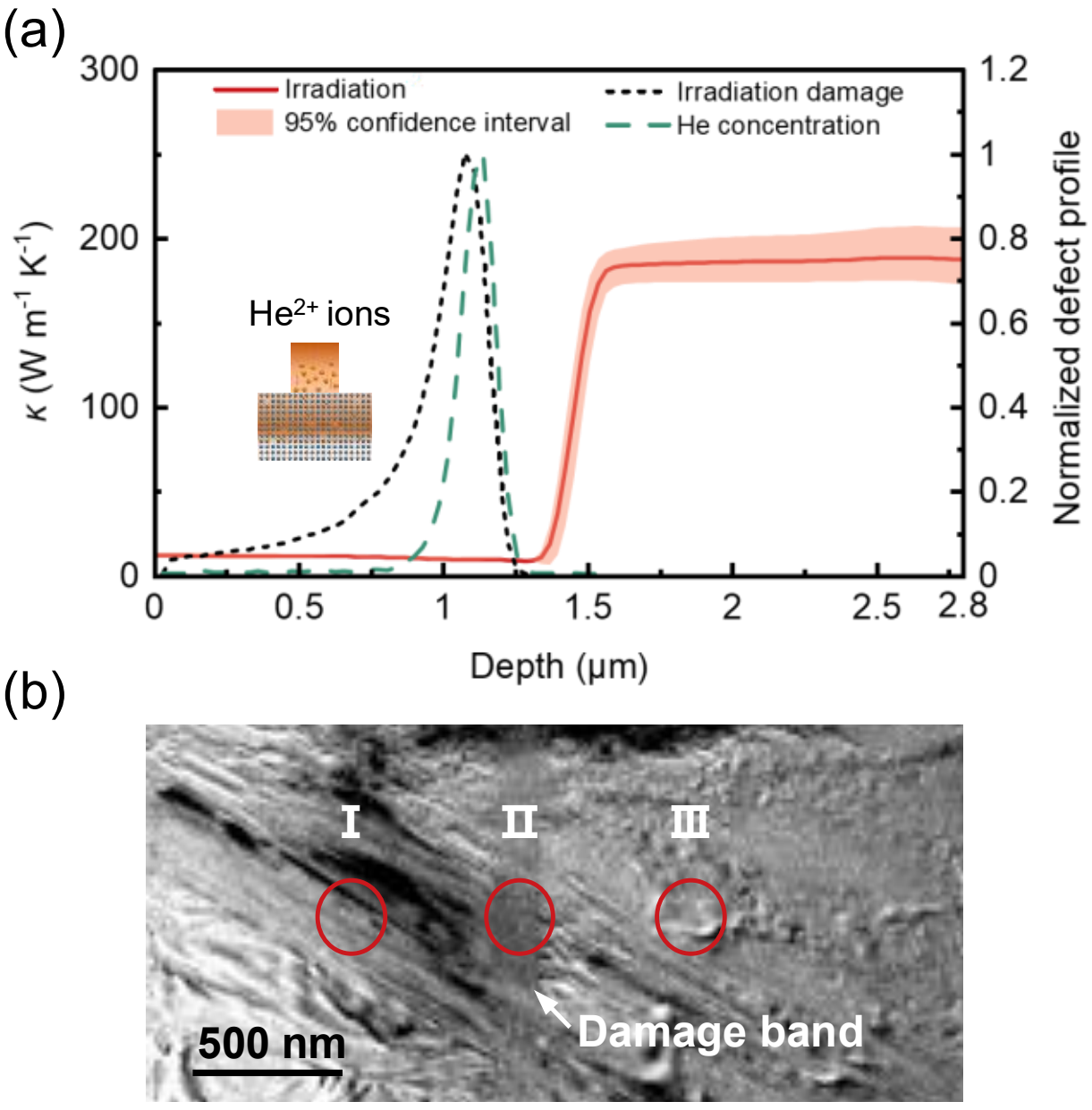

**Figure 6. Correlation between reconstructed thermal conductivity and irradiation-induced damage in SiC.** (a) Depth-dependent thermal-conductivity profile reconstructed by TNN-FDTR (red solid line), showing strong conductivity suppression in the implanted region, in agreement with the SRIM-simulated damage(black dotted line) and He distributions(green dashed line). The shaded region denotes the reconstruction uncertainty. (b) Cross-sectional TEM image showing the buried damage band. Regions I–III mark representative locations selected for HRTEM and FFT analysis. The black scale bar represents 500 nm.

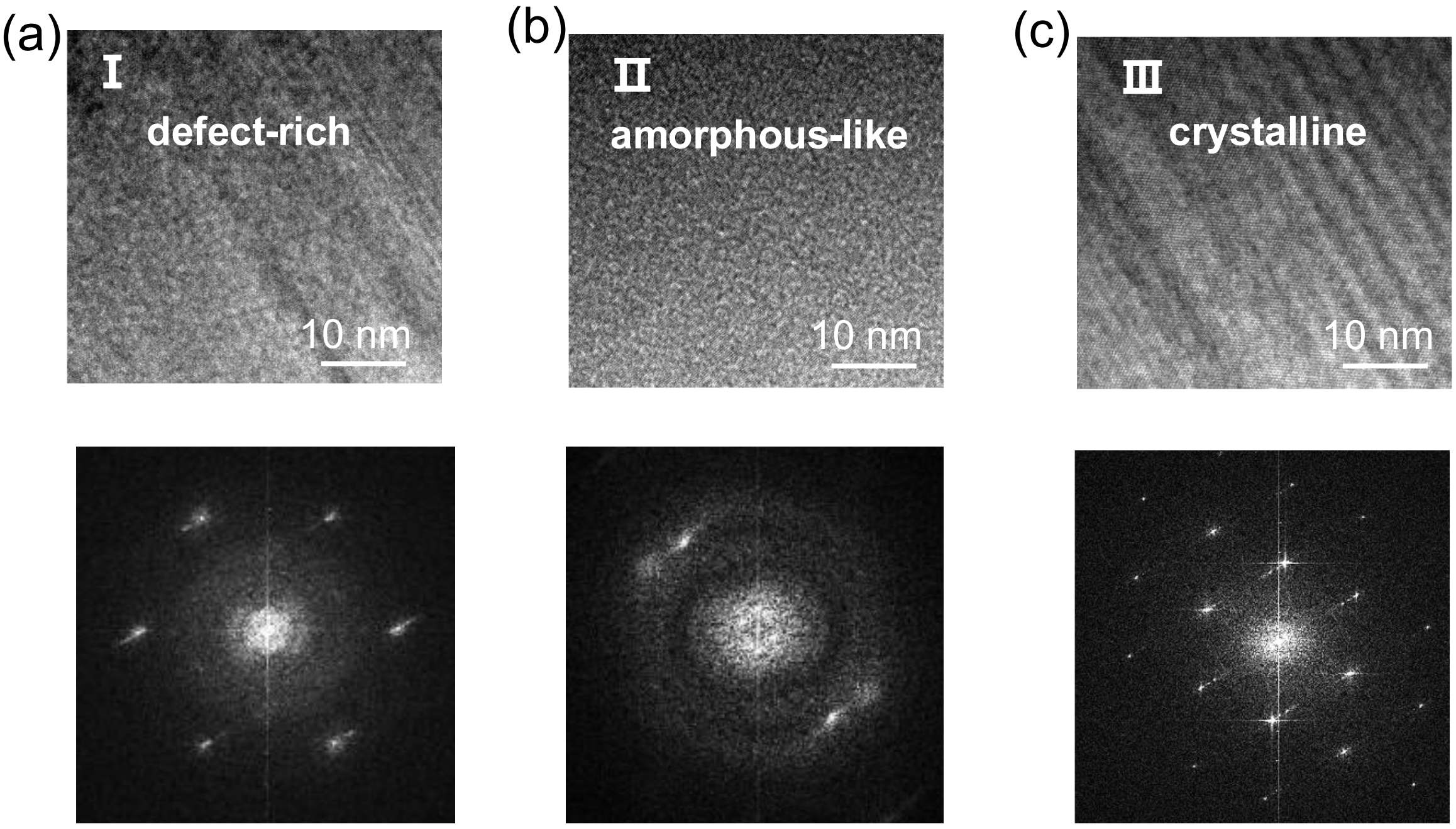

**Figure 7. HRTEM and FFT characterization of irradiation-induced structural damage.** (a) Region I before the buried damage band, showing a defect-rich crystalline structure. (b) Region II within the damage band, showing a predominantly amorphous-like structure. (c) Region III beyond the damage band, showing preserved crystalline order. High-resolution transmission electron microscopy (HRTEM) images of the as-irradiated silicon carbide sample are shown in the upper row, with the corresponding fast Fourier transform (FFT) patterns directly below. White scale bars in the HRTEM images represent 10 nm.

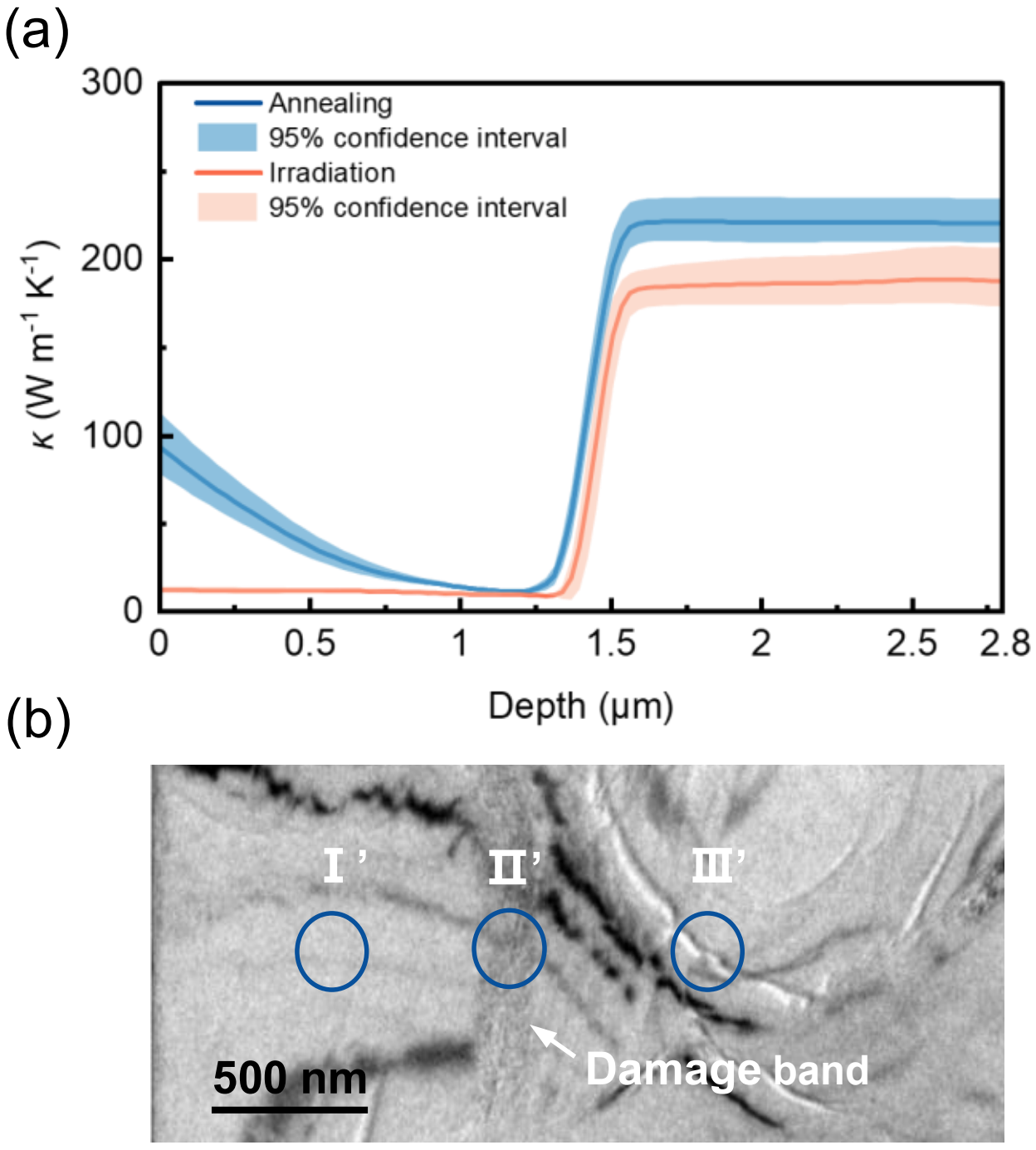

**Figure 8. Reconstructed depth-dependent thermal recovery and residual damage after annealing.** (a) Reconstructed depth-dependent thermal-conductivity profiles of the as-irradiated (orange solid lines) and annealed SiC samples (blue solid line), showing partial recovery after annealing while residual suppression remains near the buried damage band. The shaded regions denote the reconstruction uncertainty. (b) Cross-sectional TEM image of the annealed sample, showing the persisting damage band. Regions I’–III’ mark representative locations selected for HRTEM and FFT analysis of local recrystallization and residual disorder. The black scale bar represents 500 nm.

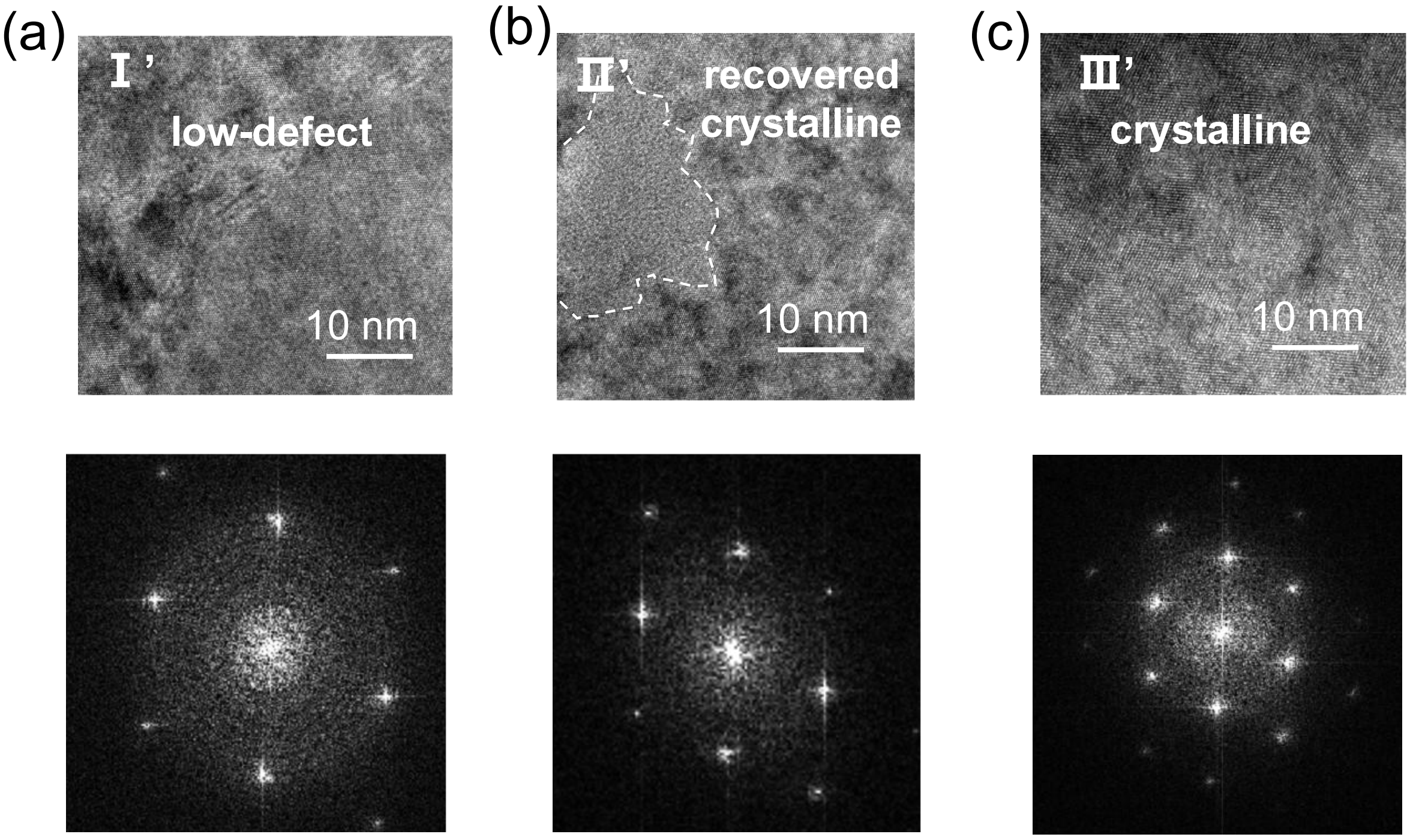

**Figure 9. HRTEM and FFT characterization of local structural recovery after annealing.** (a) Region I′ before the damage band, showing a relatively low-defect crystalline structure. (b) Region II′ within the residual damage band, showing a heterogeneous structure with locally recovered crystalline areas and residual defect clustering; the white dashed outline marks the area identified as defect clustering. (c) Region III′ beyond the damage band, showing crystalline order. High-resolution transmission electron microscopy (HRTEM) images are shown in the upper row, with the corresponding fast Fourier transform (FFT) patterns directly below. White scale bars in the HRTEM images represent 10 nm.

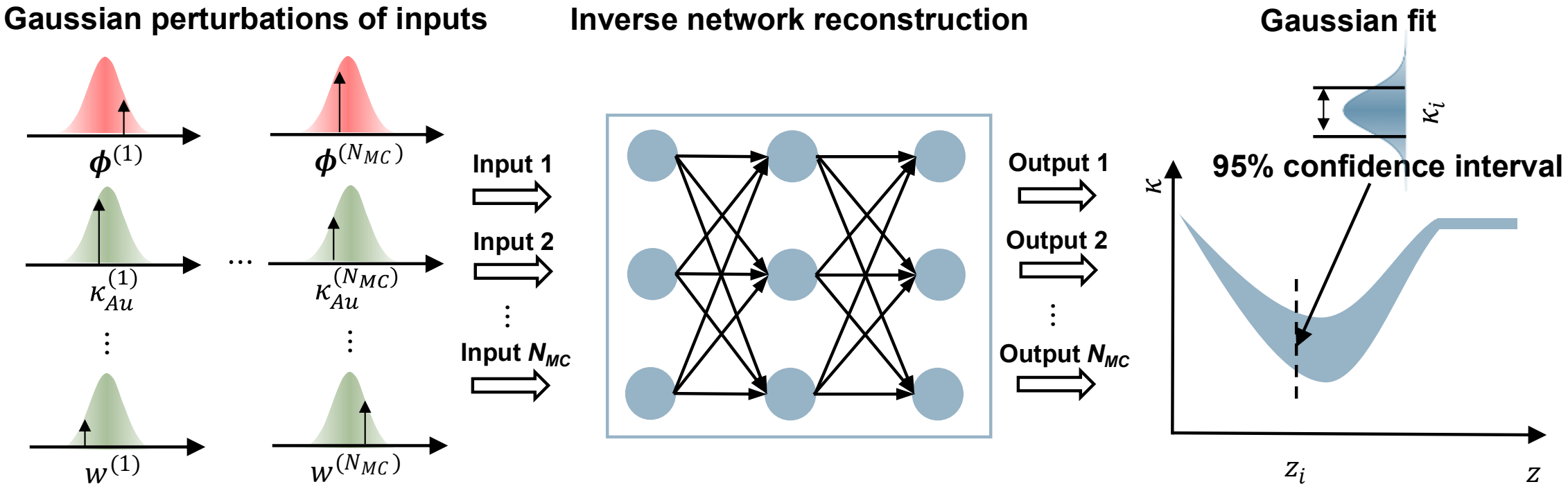

**Figure 10. Schematic of the uncertainty analysis based on the Monte Carlo (MC) method.** Gaussian perturbations of the phase $\phi$ (pink distributions) and auxiliary parameters (green distributions) generate $N_{MC}$ input realizations. At each depth $z_i$, a Gaussian distribution is fitted to the thermal-conductivity values $\kappa_i$ reconstructed from the Monte Carlo realizations. The corresponding 95% confidence interval is determined from the fitted distribution, and these intervals collectively form the blue shaded confidence band along depth.